\documentclass[10pt]{article}

\usepackage[margin=1in]{geometry}
\usepackage[T1]{fontenc}
\usepackage[utf8]{inputenc}
\usepackage{amsmath,amsthm,mathtools}
\usepackage{newpxtext,newpxmath}
\usepackage{microtype}
\usepackage{enumitem}
\usepackage{xcolor}
\usepackage{tikz}
\usetikzlibrary{arrows.meta,positioning}

\definecolor{linkblue}{RGB}{25,80,140}
\definecolor{arrowblue}{RGB}{45,95,145}
\definecolor{setfill}{RGB}{238,243,248}
\definecolor{setdraw}{RGB}{90,115,140}

\usepackage[
  colorlinks=true,
  linkcolor=linkblue,
  citecolor=linkblue,
  urlcolor=linkblue
]{hyperref}

\theoremstyle{plain}
\newtheorem{theorem}{Theorem}
\newtheorem{lemma}{Lemma}

\newcommand{\steparrow}[1]{\xrightarrow{\,#1\,}}
\hypersetup{
  pdftitle={Logarithmic Subsidies Suffice for Envy-Freeness with Monotone Valuations},
  pdfauthor={Max Dupré la Tour, Simon Mackenzie, Mashbat Suzuki}
}

\title{\bfseries Logarithmic Subsidies Suffice for Envy-Freeness with Monotone Valuations}
\author{%
  Max Dupré la Tour\textsuperscript{1,2}\qquad
  Simon Mackenzie\textsuperscript{3}\qquad
  Mashbat Suzuki\textsuperscript{3}\\[0.5em]
  \normalsize\textsuperscript{1}RIKEN Center for Advanced Intelligence Project\\
  \normalsize\textsuperscript{2}The University of Tokyo\\
  \normalsize\textsuperscript{3}UNSW Sydney%
}
\date{}

\begin{document}
\maketitle

\begin{abstract}
\noindent
We study fair division with subsidies for $n$ agents with monotone
valuations over indivisible goods and marginal values bounded by one.
We give a deterministic polynomial-time algorithm that achieves
envy-freeness with a subsidy of $O(\log n)$ per agent. This improves the previous best upper bound of $O(\sqrt{n\log n})$ per agent. Whether a constant subsidy per agent suffices remains open.
\end{abstract}

\section{Introduction}

How can we fairly divide goods that cannot be split? Heirs face this question when they divide an estate, and so do housemates who assign rooms and organizations that share equipment among their members. A central notion of fairness is \emph{envy-freeness}~\cite{Foley67}, which asks that no agent prefer another agent's share to her own. Each agent can check this condition using only her own values. When goods are indivisible, however, it may be impossible to satisfy. Consider, for example, two agents dividing a single good that both value positively. Whoever does not receive it envies the other.

Money offers a way out. We can compensate agents for receiving less desirable bundles, although doing so may give others a reason to envy them. Classical work in economics studied such compensations when each agent receives at most one object~\cite{Maskin87,ADG91}. Halpern and Shah~\cite{HS19} initiated the study of the general problem, where an agent may receive any number of goods and the money is a subsidy from outside. Since someone has to provide these subsidies, their size determines whether envy-freeness is affordable.

How much must we be prepared to pay \emph{each} agent? Throughout, we assume that adding a good to a bundle increases its value by at most one dollar. For additive valuations, Brustle et al.~\cite{BDNSV20} showed that one dollar per agent always suffices. As observed by Halpern and Shah~\cite{HS19}, a single good valued at one dollar by each of $n$ agents shows that this bound is tight and that a total subsidy of $n-1$ dollars can be necessary.

What happens if we drop additivity? Perhaps surprisingly, we still do not know of any instance with monotone valuations for which one dollar per agent is insufficient. Yet the best previous upper bound was $O(\sqrt{n\log n})$ per agent~\cite{DS26}. In this work, we show that a logarithmic subsidy suffices.

\begin{theorem}\label{thm:main}
Suppose $n$ agents have monotone valuations for indivisible goods, and
adding a good to any bundle increases its value by at most one
for every agent. There is a deterministic polynomial-time algorithm that
allocates all the goods and achieves envy-freeness with a subsidy of
$O(\log n)$ per agent.
\end{theorem}

More precisely, our algorithm guarantees a subsidy of at most $2+5\log_2 n$ per agent and a total subsidy of at most $(n-1)(2+5\log_2 n)$.

\begin{table}[htbp]
\centering
\renewcommand{\arraystretch}{1.18}
\begin{tabular*}{\linewidth}{@{\extracolsep{\fill}}lcc@{}}
\hline
\textbf{Result} & \textbf{Per agent subsidy} & \textbf{Total subsidy} \\
\hline
Brustle et al.~\cite{BDNSV20} & $2(n-1)$ & $2(n-1)^2$ \\
Kawase et al.~\cite{KMSTY25} ($n\ge3$) & $n-3/2$ & $(n^2-n-1)/2$ \\
Dupr\'e la Tour and Suzuki~\cite{DS26} (existential) & $O(\sqrt{n\log n})$ & $O(n^{3/2}\sqrt{\log n})$ \\
\textbf{This work} (Theorem~\ref{thm:main}) & $\boldsymbol{O(\log n)}$ & $\boldsymbol{O(n\log n)}$ \\
\hline
Lower bound (one good) & $1$ & $n-1$ \\
\hline
\end{tabular*}
\caption{Worst-case subsidy bounds for $n$ agents with monotone valuations and marginal values in $[0,1]$.}
\label{tab:bounds}
\end{table}

\paragraph{Our approach.}
We start with empty bundles and allocate the goods in rounds, maintaining envy-freeness with subsidies throughout. We call a bundle with a subsidy of at least one dollar a \emph{root}. If there are no roots, we first increase every subsidy by one dollar.

Suppose we wish to add an unallocated good $g$ to a root $A$. We first decrease the subsidy of the enlarged bundle by one dollar. Since the marginal value of $g$ is at most one dollar, no agent strictly prefers the enlarged bundle to her own after accounting for subsidies. We then adjust the subsidies so that some agent is indifferent between keeping her bundle and taking the enlarged bundle. If she takes the enlarged bundle, she frees her old bundle, which another indifferent agent can take, and so on. We show that the subsidies can be chosen so that this chain of exchanges frees a root $B$, possibly different from $A$. We represent this proposal by an arrow $A\steparrow{g}B$. Our algorithm proceeds in two phases.

\emph{When there are at least as many unallocated goods as roots,} we associate a distinct good with each root and consider the corresponding proposal. Every root has an outgoing arrow, so there must be a directed cycle.\footnote{Chaudhury et al.~\cite{CKMS21} use a very similar argument in their algorithm for envy-freeness up to any good (EFX) with charity.} Along this cycle, the bundles we free are precisely those we wish to enlarge. We show that we can carry out all these exchanges simultaneously while preserving envy-freeness and keeping every subsidy below two dollars.

Since there are at most $n$ roots, the first phase continues as long as at least $n$ goods remain unallocated. Thus, regardless of the initial number $m$ of goods, we enter the second phase with fewer than $n$ goods left to allocate and a subsidy of less than two dollars per agent. This is why our subsidy bound is independent of $m$.

\emph{When there are fewer unallocated goods than roots,} the previous argument no longer guarantees the existence of such a cycle. Our key idea is to allow more flexibility in choosing where each arrow points, at the cost of raising the subsidy limits of some bundles by one dollar.

To control these increases, we initially give each bundle weight one and double its weight whenever we raise its subsidy limit by one dollar. This makes it increasingly costly to raise the same bundle's limit repeatedly. Our main technical contribution is to show that we can always choose cycles with distinct goods while keeping the total weight polynomial in $n$. Consequently, each bundle's subsidy limit increases at most $O(\log n)$ times.

\subsection{Related work}\label{sec:related}

\paragraph{Additive valuations.}
Halpern and Shah~\cite{HS19} introduced the subsidy model for indivisible goods with additive valuations. They showed that an allocation can be made envy-free with subsidies if and only if no reassignment of its bundles increases the sum of the agents' values. For any such allocation, they gave a polynomial-time algorithm to compute the minimum subsidy required by each agent.

Halpern and Shah~\cite{HS19} showed that one dollar per agent suffices for two agents and, for any number of agents, for identical or binary additive valuations. Brustle et al.~\cite{BDNSV20} established this bound for all additive valuations and gave a polynomial-time algorithm. Wu et al.~\cite{WZZ23} extended the result to additive chores, and Lu et al.~\cite{LMS26} to arbitrary mixtures of additive goods and chores.

\paragraph{Subsidies beyond additivity.}
For matroid-rank valuations, Goko et al.~\cite{GIKMSTYY24} achieved the one-dollar bound while maximizing total welfare. Barman et al.~\cite{BKNS22} extended the bound to all dichotomous valuations, whose marginal values lie in $\{0,1\}$. Sarkar and Sadhukhan~\cite{SS26} obtained the same guarantee for dichotomous chores and for mixtures of dichotomous goods and chores in which all agents agree on which items are goods and which are chores.

Li et al.~\cite{LSSX26} showed that one dollar per agent also suffices for monotone valuations in the multigraph model. Each good corresponds to an edge between two agents. Only these two agents can value the good, and one of them must receive it.

For general monotone valuations, Brustle et al.~\cite{BDNSV20} obtained a subsidy bound of $2(n-1)$ per agent. Kawase et al.~\cite{KMSTY25} subsequently improved this bound to $n-\tfrac{3}{2}$ per agent for $n\ge3$. Both bounds grow linearly with $n$. In their survey, Liu et al.~\cite[Open Question~9]{LLSW24} asked whether a subquadratic total subsidy suffices.

\paragraph{Topological methods.}
Dupr\'e la Tour and Fujii~\cite{DF25} answered this question affirmatively when $n$ is a prime power. Their result allows arbitrary valuations with marginal values in $[-1,1]$. Using a necklace-splitting argument~\cite{JPZ21}, they showed that the items can be partitioned so that each agent's values for any two bundles differ by at most $O(\sqrt{n\log n})$. A welfare-maximizing assignment of these bundles then gives the same bound on each agent's subsidy.

Bounding subsidies by discrepancy alone cannot yield an $o(\sqrt n)$ bound per agent. Indeed, Manurangsi and Meka~\cite[Corollary~3.3]{MM26} show that discrepancy can be $\Omega(\sqrt n)$ even for binary additive valuations, for which one dollar per agent suffices~\cite{BDNSV20}.

Dupr\'e la Tour and Suzuki~\cite{DS26} obtained an $O(\sqrt{n\log n})$ subsidy bound per agent for every $n$ when all bundle values are nonnegative or all are nonpositive, again with marginal values in $[-1,1]$. Their proof uses the KKM lemma~\cite{KKM29} to construct a random partition in which all bundles have the same expected price. A concentration argument~\cite{McD89} then gives a partition with small price differences, which translate into small subsidies.

Both results are existential. Dupr\'e la Tour and Suzuki~\cite[Section~6]{DS26} asked whether their bound could be achieved in polynomial time. For monotone goods, Theorem~\ref{thm:main} answers this question with a deterministic polynomial-time algorithm that guarantees a subsidy of $O(\log n)$ per agent.

\paragraph{Other related work.}
Envy-freeness with subsidies has also been studied under unequal entitlements~\cite{KEetal25}, in online settings~\cite{KMNP26}, and for random valuations~\cite{Wu26}. Other work considers the computational complexity of minimizing subsidies~\cite{CI21}, the relationship between envy-freeness and welfare under budget-balanced transfers~\cite{NSV21}, and the compatibility of envy-freeability with other fairness guarantees~\cite{ALMS26,PV26}. Subsidies have also been studied for other fairness notions such as proportionality~\cite{GSW26,WXZ25b,WZZ26}, maximin share fairness~\cite{WXZ25a}, and equitability~\cite{WW25}.

\section{Preliminaries}\label{sec:prelim}

\paragraph{Valuations.}
Let $[n]=\{1,\dots,n\}$ be a set of $n\ge 1$ agents and let $M$ be a set of $m$ indivisible goods.
Agent $i$ has a valuation $v_i\colon 2^M\to\mathbb{R}_{\ge 0}$ with $v_i(\varnothing)=0$.
For every agent $i$, every bundle $S\subseteq M$, and every good $g\notin S$, we assume
\begin{equation}\label{eq:marginals}
0 \le v_i(S \cup \{g\}) - v_i(S) \le 1.
\end{equation}
The lower bound expresses monotonicity and the upper bound fixes the scale. We make no assumption of additivity or submodularity. A value query specifies an agent $i$ and a set $S\subseteq M$ and returns $v_i(S)$.

\paragraph{Bundles and packages.}
We keep $n$ pairwise disjoint bundles $B_1,\dots,B_n$. Their labels distinguish them even when several are empty. A good outside their union is \emph{unallocated}. We write $k$ for the number of such goods.

A \emph{package} is a bundle $B_j$ together with its nonnegative subsidy $p_j$. Agent $i$ assigns utility $v_i(B_j)+p_j$ to this package. A package is a \emph{favorite} of $i$ if it maximizes this utility over the $n$ packages. An agent may have several favorites.

\paragraph{Ownership and envy-freeness.}
The bundle profile $\mathcal{B}=(B_1,\dots,B_n)$ and subsidy vector $p=(p_1,\dots,p_n)$ determine the $n$ packages. A \emph{matching} $\sigma$ assigns each package to an agent. Formally, $\sigma$ is a bijection from bundle labels to agents, and agent $\sigma(j)$ owns $(B_j,p_j)$.

The matching $\sigma$ is \emph{envy-free} for $\mathcal{B}$ and $p$ if every agent owns a favorite package, that is, if
\[
 v_{\sigma(j)}(B_j)+p_j \ \ge\ v_{\sigma(j)}(B_\ell)+p_\ell
 \qquad\text{for all }j,\ell\in[n].
\]

\paragraph{Bundle weights.}
Even small increases in a bundle's subsidy can add up over many rounds. We give each label $j$ a \emph{weight} $w_j\ge 1$, which is always a power of two. We double $w_j$ whenever we raise the upper bound on $p_j$ by one dollar. The weight stays with the label when the owner changes. Let $w=(w_1,\dots,w_n)$ be the weight vector.

\section{Overview of the Algorithm}\label{sec:plan}

We start with the state $(\mathcal{B}^0,p^0,\sigma^0,w^0)$ given by
\[
   \mathcal{B}^0=(\varnothing,\dots,\varnothing),\qquad
   p^0=(0,...,0),\qquad
   \sigma^0(j)=j\ \text{for all }j\in[n],\qquad
   w^0=(1,...,1).
\]
Initially, all $m$ goods are unallocated.

The algorithm proceeds in rounds. In each round, we enlarge one or more bundles by adding unallocated goods. Once a good enters a bundle, it stays there, although the bundle may change owners. We update the subsidies and weights while maintaining two invariants. The algorithm terminates when all goods have been allocated.

At the beginning and end of each round, the current state $(\mathcal{B},p,\sigma,w)$ satisfies the following invariants.
\begin{enumerate}[label=\textbf{(I\arabic*)},leftmargin=1.8em,itemsep=4pt,topsep=4pt]
\item \textbf{Envy-freeness.} The matching $\sigma$ is envy-free for the bundle profile $\mathcal{B}$ and subsidies $p$.
\item \textbf{Subsidy bound.} For each label $j$, the subsidy $p_j$ and weight $w_j$ satisfy
\begin{equation}\label{eq:subsidy-weight}
      w_j\ge 1 \qquad\text{and}\qquad 0\le p_j<2+\log_2 w_j.
\end{equation}
\end{enumerate}
Both invariants hold initially.

Let $W=\sum_{j=1}^n w_j$ denote the total weight. Since $w_j\le W$ for every $j$, invariant (I2) guarantees a logarithmic bound on each subsidy as long as $W$ remains polynomially bounded in $n$. The following lemma shows that we can keep $W$ unchanged as long as at least $n$ goods remain unallocated. Once fewer than $n$ goods remain, it bounds the increase in $W$ in each round.

\begin{lemma}[Progress in one round]\label{lem:round}
Suppose that $k\ge 1$ goods remain unallocated and that the current state $(\mathcal{B},p,\sigma,w)$ satisfies (I1) and (I2).

In polynomial time, we can enlarge one or more bundles by adding a total of $b\ge 1$ of the remaining goods, leaving $k'=k-b$ goods unallocated. The resulting state $(\mathcal{B}',p',\sigma',w')$ satisfies both invariants.

Moreover, the new total weight $W'=\sum_{j=1}^n w'_j$ satisfies
\begin{equation}\label{eq:progress}
  \begin{cases}
    W'=W & \text{if } k\ge n,\\[4pt]
    \dfrac{W'}{W}\le 1+\dfrac{4b}{k} & \text{if } k<n.
  \end{cases}
\end{equation}
\end{lemma}

\begin{proof}[Proof of Theorem~\ref{thm:main} assuming Lemma~\ref{lem:round}]
Starting from the initial state, apply Lemma~\ref{lem:round} repeatedly until all goods have been allocated. Each round allocates at least one good, so the algorithm terminates after at most $m$ rounds. The bundles then partition $M$, and (I1) gives envy-freeness with the final subsidies.

Consider the first state with $k<n$, which may be the initial state, and let $k_0$ be the number of unallocated goods in this state. We still have $W=n$ because every earlier round began with $k\ge n$ and hence left $W$ unchanged by~\eqref{eq:progress}.

In each remaining round, since $k'+1=k-b+1\le k$, we have
\[
   \frac{W'}{W}
   \le 1+\frac{4b}{k}
   \le \left(1+\frac{b}{k}\right)^4
   \le \left(1+\frac{b}{k'+1}\right)^4
   =\left(\frac{k+1}{k'+1}\right)^4.
\]
Multiplying over all remaining rounds and telescoping gives
\[
   W_{\mathrm{final}}\le n(k_0+1)^4\le n^5.
\]
By~\eqref{eq:subsidy-weight}, every final subsidy therefore satisfies
\[
      p_j<2+\log_2 w_j\le 2+\log_2 W_{\mathrm{final}}\le 2+5\log_2 n.
\]
This completes the proof of Theorem~\ref{thm:main}.
\end{proof}

To obtain the total subsidy bound of $(n-1)(2+5\log_2 n)$, we may subtract $\min_j p_j$ from every subsidy. This preserves envy-freeness and leaves all subsidies nonnegative, with at least one equal to zero.

\paragraph{Running time.}
As we show in the proof of Lemma~\ref{lem:round}, a round with $k$ unallocated goods uses at most $n^2(1+k)$ value queries and $O(kn^3)$ arithmetic operations and comparisons. Since $k\le m$ and there are at most $m$ rounds, the algorithm uses $O(m^2n^2)$ value queries and $O(m^2n^3)$ arithmetic operations and comparisons.

\section{One Round of the Algorithm}\label{sec:round}

Suppose $k\ge 1$ goods remain unallocated and the current state satisfies the hypotheses of Lemma~\ref{lem:round}. In this section, we reduce the problem of carrying out one round of the algorithm to finding a suitable cycle of exchanges. We show how to perform these exchanges while preserving both invariants and satisfying the weight bound in~\eqref{eq:progress}.

\subsection{Offers and exchange paths}\label{sec:offers}

Consider adding an unallocated good $g$ to a bundle $B_x$. We want to choose the subsidy of the enlarged bundle so that no agent strictly prefers the resulting package to the original one. Since the marginal value of $g$ is at most one dollar for every agent, it suffices to reduce the subsidy from $p_x$ to $p_x-1$.

To keep the resulting subsidy nonnegative, we restrict our attention to bundles with a subsidy of at least one dollar. If every subsidy is below one dollar, we first increase all subsidies by one dollar. This preserves all utility differences and hence (I1). Moreover, all subsidies remain below two dollars, so (I2) still holds.

We call a bundle $B_r$ a \emph{root} if its subsidy $p_r$ is at least one dollar. The roots form the nonempty set
\[
       X=\{B_r:r\in[n],\ p_r\ge 1\}.
\]
For each root $B_x\in X$ and each unallocated good $g$, let $Q_{xg}=B_x\cup\{g\}$. We call the package $(Q_{xg},p_x-1)$ an \emph{offer}.

This gives exactly $|X|k$ temporary offers, indexed by the pairs $(B_x,g)$. We keep all $n$ old packages available. By the upper bound on marginal values in~\eqref{eq:marginals}, every agent weakly prefers $(B_x,p_x)$ to $(Q_{xg},p_x-1)$. Thus each agent still owns a favorite among all the choices.

\paragraph{Freeing a bundle.}
If an agent takes the enlarged bundle $Q_{xg}$, she leaves her old bundle free. Another agent can then take that bundle and free her own. We want each agent who moves to be indifferent between the package she gives up and the one she takes.

We form a directed graph with $n+|X|k$ vertices, one for each old package and one for each offer. We denote each vertex by its labelled bundle $D$ and write $p(D)$ for its subsidy. Thus $p(B_j)=p_j$ and $p(Q_{xg})=p_x-1$.

Draw an edge from each old bundle \(B_j\) to every vertex \(D\). Its length is the utility gap of the current owner $\sigma(j)$ before the subsidy adjustments described below,
\[
  \ell(B_j,D)=\bigl(v_{\sigma(j)}(B_j)+p_j\bigr)
             -\bigl(v_{\sigma(j)}(D)+p(D)\bigr).
\]
All lengths are nonnegative. Offers have no outgoing edges. Along a simple path of zero-length edges,
\[
     B_r\longrightarrow\cdots\longrightarrow B_j\longrightarrow Q_{xg},
\]
each owner can take the next package without losing utility. This assigns the offer and \emph{frees} $B_r$.

\paragraph{Adjusting the utility gaps.}
Such a path need not exist at the current subsidies. Our goal is to adjust the subsidies so that such a path exists while keeping every agent willing to retain her current bundle.

For each vertex $D$, whether an old bundle or an offer, let $\delta(D)$ denote the proposed increase in its subsidy. Every agent continues to own a favorite package if and only if the following \emph{envy-freeness constraints} hold
\begin{equation}\label{eq:extra}
    \delta(D)-\delta(B_j)\le\ell(B_j,D)
    \qquad\text{for every edge }B_j\to D.
\end{equation}
We call an edge \emph{tight} if its constraint holds with equality. Thus, an edge $B_j\to D$ is tight precisely when $\sigma(j)$ is indifferent between $B_j$ and $D$ under the adjusted subsidies.

For a path $P$, let $\ell(P)$ denote the sum of its edge lengths. Let $d(B_r,D)$ denote the length of a shortest path from a root $B_r$ to a vertex $D$, allowing the empty path.

Suppose the envy-freeness constraints hold and we keep the subsidy of $B_r$ fixed. Summing~\eqref{eq:extra} along any path $P$ from $B_r$ to $D$ gives
\[
    \delta(D)\le\ell(P),
\]
with equality if and only if every edge of $P$ is tight. It follows that
\[
    \delta(D)\le d(B_r,D).
\]
If this bound is attained, every shortest path from $B_r$ to $D$ consists of tight edges. Conversely, if the bound is not attained, no path from $B_r$ to $D$ can consist entirely of tight edges.

In particular, we can assign an offer $Q_{xg}$ and free $B_r$ through a sequence of indifferent exchanges if and only if $\delta(Q_{xg})=d(B_r,Q_{xg})$.

For each offer $Q_{xg}$, the direct edge from $B_x$ to $Q_{xg}$ gives
\begin{equation}\label{eq:own-offer}
   d(B_x,Q_{xg})\le \ell(B_x,Q_{xg})
      =1-\bigl(v_{\sigma(x)}(Q_{xg})-v_{\sigma(x)}(B_x)\bigr)\le 1.
\end{equation}
Here the last inequality follows from monotonicity.

\subsection{The case \texorpdfstring{$k\ge |X|$}{k ≥ |X|}}\label{sec:many}

Suppose $k\ge |X|$. In this subsection, we show how to construct a cycle of exchanges while keeping the subsidies of all roots fixed. We first determine which root to free for each offer. We then use the assumption that $k\ge |X|$ to find a cycle of exchanges involving distinct goods.

For each offer $Q_{xg}$, choose a root $B_r$ minimizing $d(B_r,Q_{xg})$, breaking ties by smaller label. Since we keep the subsidies of all roots fixed, this closest root gives the tightest upper bound on the subsidy increase at $Q_{xg}$. By~\eqref{eq:own-offer}, this bound is at most one dollar.

If we attain this bound while satisfying the envy-freeness constraints~\eqref{eq:extra}, every shortest path from $B_r$ to $Q_{xg}$ consists of tight edges. We can then assign $Q_{xg}$ and free $B_r$. However, if $B_r\ne B_x$, we still need to free $B_x$, since its goods are now part of $Q_{xg}$.

\paragraph{The proposal graph.}
We represent the proposal to add $g$ to $B_x$ and free $B_r$ by the arrow $B_x\steparrow{g}B_r$. Its tail is the bundle we enlarge, and its head is the bundle we free. The corresponding exchange path thus starts at the head of the arrow,
\[
  \underbrace{B_x\steparrow{g}B_r}_{\text{proposal}}
  \qquad\qquad
  \underbrace{B_r\longrightarrow\cdots\longrightarrow Q_{xg}}_{\text{exchange path}} .
\]
Drawing one such arrow for each pair $(B_x,g)$ gives the \emph{proposal graph} $G(X)$ on the roots.

\begin{figure}[htbp]
\centering
\begin{tikzpicture}[
  >=Stealth,
  bundle/.style={draw=black!75, rounded corners=3pt, minimum width=28pt, minimum height=18pt, inner sep=3pt, font=\small},
  offer/.style={bundle, dashed},
  rootnode/.style={draw=black!75, circle, minimum size=19pt, inner sep=1pt, font=\small},
  move/.style={->, thick, draw=black!75},
  cyc/.style={->, thick, draw=arrowblue}
]
  \node[font=\small\bfseries] at (2.6,2.3) {Exchange paths};
  \node[font=\small\bfseries,text=arrowblue] at (8.7,2.3) {Cycle of proposals};
  \node[bundle] (Br)  at (0, 1.25) {$B_r$};
  \node[bundle] (By)  at (2.6, 1.25) {$B_y$};
  \node[offer]  (Qxg) at (5.2, 1.25) {$Q_{xg}$};
  \node[bundle] (Bx)  at (2.6, 0) {$B_x$};
  \node[offer]  (Qrh) at (5.2, 0) {$Q_{rh}$};
  \draw[move] (Br) -- node[above, font=\small] {$\sigma(r)$} (By);
  \draw[move] (By) -- node[above, font=\small] {$\sigma(y)$} (Qxg);
  \draw[move] (Bx) -- node[above, font=\small] {$\sigma(x)$} (Qrh);

  \node[rootnode] (x) at (7.6, 0.625) {$B_x$};
  \node[rootnode] (r) at (9.8, 0.625) {$B_r$};
  \draw[cyc] (x) to[bend left=35] node[above, font=\small, text=black] {$g$} (r);
  \draw[cyc] (r) to[bend left=35] node[below, font=\small, text=black] {$h$} (x);
\end{tikzpicture}
\caption{The proposal $B_x\steparrow{g}B_r$ uses the upper path, which assigns $Q_{xg}$ and frees $B_r$. The proposal $B_r\steparrow{h}B_x$ uses the lower path, which assigns $Q_{rh}$ and frees $B_x$. Agents label the edges on the left and goods label the arrows on the right.}
\label{fig:cycle}
\end{figure}
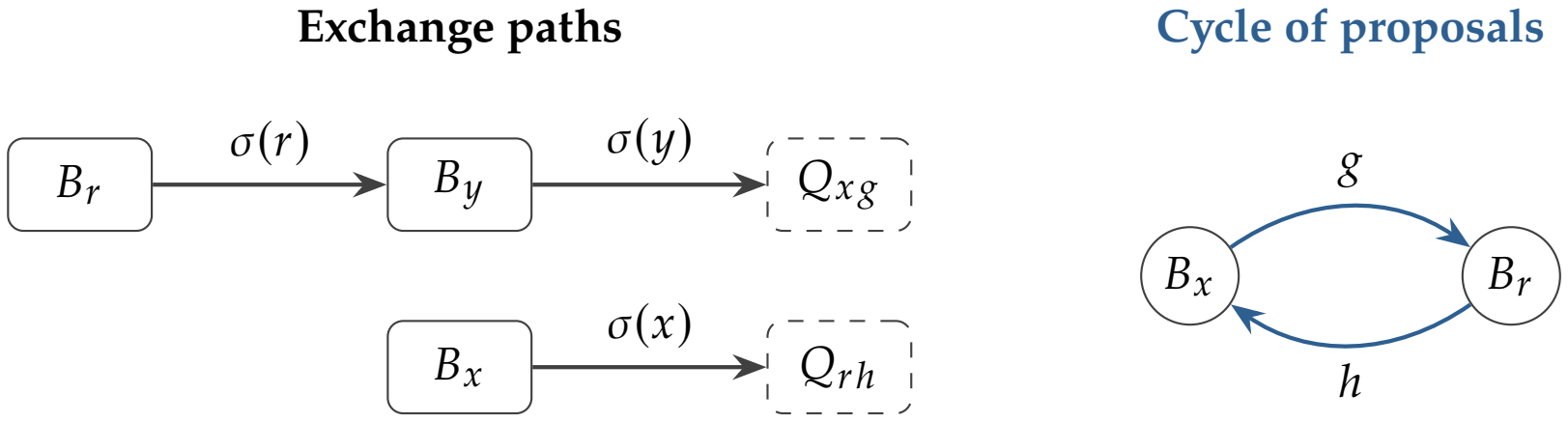

If $B_r=B_x$, we free exactly the bundle we need to replace. Otherwise we can try to enlarge $B_r$ with another good and free $B_x$ in return (Figure~\ref{fig:cycle}). More generally, we seek a \emph{proposal cycle} $C$ of the form
\[
      R_0\steparrow{h_1}R_1\steparrow{h_2}\cdots
      \steparrow{h_b}R_b=R_0,
\]
where $b\ge1$, the roots $R_0,\dots,R_{b-1}\in X$ are distinct, and the unallocated goods $h_1,\dots,h_b$ are distinct. A loop is allowed. Since the heads and tails of the cycle form the same set, carrying out the proposals would free exactly the bundles that the $b$ offers replace.

\paragraph{Finding a cycle.}
Pair each root with a distinct unallocated good and keep only the corresponding arrows. Every vertex now has outdegree one, so the resulting graph contains a directed cycle. By construction, its arrows have distinct labels.

It remains to show that we can carry out all the exchanges on this cycle simultaneously. For each arrow $B_x\steparrow{g}B_r$ of the cycle, choose a shortest path from $B_r$ to $Q_{xg}$. We need to show that these paths are vertex-disjoint and that we can satisfy all envy-freeness constraints while making every edge of the chosen paths tight. Together, these properties ensure that the exchanges preserve (I1).

In Section~\ref{sec:exchange}, we show that this is possible while keeping the subsidies of all roots fixed and increasing every other subsidy by at most one dollar. Consequently, each enlarged bundle receives at most the subsidy of the root it replaces, and each bundle outside $X$ receives less than two dollars. Thus, whenever there are at least as many unallocated goods as roots, we can perform a round while preserving both invariants and leaving all weights unchanged. Since there are at most $n$ roots, this holds in particular whenever $k\ge n$.

\subsection{The case \texorpdfstring{$k<|X|$}{k < |X|}}\label{sec:conditions}

When $k<|X|$, the proposal graph $G(X)$ need not contain a proposal cycle. To obtain one, we allow the subsidies of some roots to increase by up to one dollar and double their weights to preserve (I2).

For example, suppose $X=\{B_x,B_r\}$ and only one good $g$ remains. If $B_r$ is strictly closer to $Q_{xg}$ than $B_x$ is, and $B_x$ is strictly closer to $Q_{rg}$ than $B_r$ is, the only directed cycle in $G(X)$ is
\[
    B_x\steparrow{g}B_r\steparrow{g}B_x.
\]
We cannot carry out both proposals because they require the same good. Can we instead add $g$ to $B_x$ and free $B_x$ itself?

To free $B_x$ while keeping its subsidy fixed, we must attain the bound $\delta(Q_{xg})=d(B_x,Q_{xg})$. However, if we also keep the subsidy of $B_r$ fixed, summing the envy-freeness constraints~\eqref{eq:extra} along a shortest path from $B_r$ to $Q_{xg}$ gives
\[
    \delta(Q_{xg})\le d(B_r,Q_{xg})<d(B_x,Q_{xg}).
\]
We must therefore allow the subsidy of $B_r$ to increase.

\paragraph{Ranking the roots.}
In general, let $Y\subseteq X$ be a nonempty set of \emph{retained roots} whose subsidies we keep fixed. We allow the subsidies of all other roots to increase and will double their weights. For each offer $Q_{xg}$, the tightest upper bound on its subsidy increase now comes from the closest retained root.

For each pair $(B_x,g)$, rank the roots by increasing $d(B_r,Q_{xg})$, breaking ties by smaller label. For each $B_x\in Y$ and each unallocated good $g$, draw the arrow $B_x\steparrow{g}B_r$ to the first retained root $B_r$ in the ranking for $(B_x,g)$. This defines the proposal graph $G(Y)$. In our example, retaining only $B_x$ gives the loop $B_x\steparrow{g}B_x$.

\paragraph{Choosing which roots to retain.}
Finding a set $Y$ for which $G(Y)$ contains a proposal cycle is easy. Indeed, we can retain any $k$ roots and apply the construction of Section~\ref{sec:many}. However, this would require doubling the weights of $|X|-k$ roots, even though the resulting cycle might allocate only one good. Our goal is therefore to find a set $Y$ and a proposal cycle in $G(Y)$ such that the total weight of the excluded roots is small relative to the length of the cycle.

We choose the cycle first and use its arrows to determine which roots to retain. For an arrow $a=B_x\steparrow{g}B_r$, let $\operatorname{pre}(a)$ denote the set of roots preceding $B_r$ in the ranking for $(B_x,g)$. We say that $a$ \emph{skips} these roots. For $a$ to appear in $G(Y)$, we must retain both $B_x$ and $B_r$ and exclude every root in $\operatorname{pre}(a)$.

Now consider a proposal cycle $C$ of length $b$ on $X$. We must exclude every root skipped by at least one arrow of $C$. We therefore set
\[
   E=\bigcup_{a\in C}\operatorname{pre}(a),
   \qquad Y=X\setminus E.
\]
For any $S\subseteq X$, write $w(S)=\sum_{B_j\in S}w_j$. Since we double the weight of each skipped root, the total weight increases by $w(E)$.

\paragraph{Valid proposal cycles.}
We call a proposal cycle $C$ of length $b$ \emph{valid} if it satisfies the following two conditions.
\begin{enumerate}[label=\textup{(\roman*)},ref=(\roman*),leftmargin=2.3em,itemsep=5pt,topsep=4pt]
  \item\label{it:compatible} \textbf{No arrow skips a root of the cycle.} For each arrow $B_x\steparrow{g}B_r$ of $C$, the head $B_r$ comes first among the roots of $C$ in the ranking for $(B_x,g)$.
  \item\label{it:cost} \textbf{The skipped weight is small.} If $k\ge n$, then $E=\varnothing$. If $k<n$, then
  \[
      \frac{w(E)}{W}\le \frac{4b}{k}.
  \]
\end{enumerate}

When $k\ge |X|$, the cycle constructed in Section~\ref{sec:many} is valid because every arrow points to the first root in its ranking, so $E=\varnothing$. For $k<|X|$, we use the following lemma, which we prove in Section~\ref{sec:selection}.

\begin{lemma}[Selection]\label{lem:selection}
Suppose $1\le k<|X|$. Given the weights of the roots and an arbitrary ranking of $X$ for each pair $(B_x,g)$, a deterministic algorithm finds a valid proposal cycle in $O(k|X|^3)$ time.
\end{lemma}

\subsection{Performing the exchanges}\label{sec:exchange}

The construction of Section~\ref{sec:many} and Lemma~\ref{lem:selection} together guarantee that we can find a valid proposal cycle in polynomial time for every $k\ge1$. It remains to show how to perform a round given such a cycle.

Fix a valid proposal cycle $C$, let $E$ be the set of roots skipped by its arrows, and set $Y=X\setminus E$. Condition~\ref{it:compatible} ensures that $C$ is a cycle in $G(Y)$, while condition~\ref{it:cost} guarantees that doubling the weights of the skipped roots respects the weight bound in~\eqref{eq:progress}.

\paragraph{Adjusting subsidies.}
All distances are computed in the full graph of Section~\ref{sec:offers} using the original edge lengths, before applying the subsidy increases $\delta$. For every old bundle or offer $D$, choose the largest increase allowed by the distances from the retained roots and the one-dollar limit,
\begin{equation}\label{eq:increase}
   \delta(D)=\min\Bigl\{1,\,\min_{B_r\in Y}d(B_r,D)\Bigr\}.
\end{equation}
The empty path gives $\delta(B_r)=0$ for each $B_r\in Y$.

\paragraph{The new weights.}
Double the weight of each skipped root and leave all other weights unchanged.
\begin{equation}\label{eq:weight}
  w'_j=
    \begin{cases}
      2w_j & \text{if }B_j\in E,\\
      w_j  & \text{if }B_j\notin E.
    \end{cases}
\end{equation}

\paragraph{The new packages.}
For each arrow $B_x\steparrow{g}B_r$ of $C$, we replace $B_x$ by $Q_{xg}$, which inherits the label $x$. All other bundles retain their contents. For every $j$, set
\begin{equation}\label{eq:update}
 B'_j=
 \begin{cases}
    Q_{jg} & \text{if $B_j\steparrow{g}B_r$ is on $C$,}\\
    B_j & \text{otherwise,}
 \end{cases}
 \qquad
 p'_j=p(B'_j)+\delta(B'_j).
\end{equation}

\paragraph{The new owners.}
For each arrow $B_x\steparrow{g}B_r$ of $C$, choose a simple shortest path from $B_r$ to $Q_{xg}$ using the original edge lengths. We perform all exchanges simultaneously, as illustrated in Figure~\ref{fig:cycle}. Along each path, every owner takes the next bundle. All other agents keep their bundles. The following lemma shows that the resulting matching $\sigma'$ is well-defined and envy-free.

\begin{lemma}[Exchange]\label{lem:exchange}
Suppose the current state $(\mathcal{B},p,\sigma,w)$ satisfies (I1) and (I2). Let $C$ be a valid proposal cycle of length $b$. The update allocates $b$ goods, leaving $k'=k-b$ goods unallocated, and the new state $(\mathcal{B}',p',\sigma',w')$ satisfies (I1) and (I2). Moreover,
\[
  \begin{cases}
    W'=W & \text{if } k\ge n,\\[4pt]
    \dfrac{W'}{W}\le 1+\dfrac{4b}{k} & \text{if } k<n.
  \end{cases}
\]
\end{lemma}

\begin{proof}
Since the $b$ goods on $C$ are distinct, the update~\eqref{eq:update} preserves the pairwise disjointness of the bundles and leaves $k'=k-b$ goods unallocated.

\paragraph{The matching $\sigma'$.}
Since $C$ is a cycle in $G(Y)$, each chosen path starts at the closest retained root to its offer, breaking ties by smaller label.

We claim that these paths are vertex-disjoint. Suppose two paths starting at distinct roots $B_r$ and $B_s$ meet at a vertex $D$. Without loss of generality, $B_r$ is closer to $D$ than $B_s$ is, or wins the tie. By following the remainder of the path from $B_s$ beyond $D$, we see that $B_r$ would also be closer to the corresponding offer or win the tie there, a contradiction.

Since the paths are disjoint, we can perform all the exchanges simultaneously. They free precisely the bundles at the heads of $C$, which are also the bundles replaced by the selected offers. Thus $\sigma'$ is a well-defined matching for $\mathcal{B}'$.

\paragraph{Envy-freeness (I1).}
First, consider the original matching $\sigma$ under the adjusted subsidies. We show that every agent still owns a favorite package, even when all offers are available. Recall that this is equivalent to satisfying the envy-freeness constraints~\eqref{eq:extra},
\[
    \delta(D)-\delta(B_j)\le\ell(B_j,D)
    \qquad\text{for every edge }B_j\to D.
\]

Consider an edge $B_j\to D$. If $\delta(B_j)=1$, then~\eqref{eq:extra} holds immediately since $\delta(D)\le 1$ and edge lengths are nonnegative. Otherwise, by~\eqref{eq:increase}, there is a retained root $B_r$ such that $\delta(B_j)=d(B_r,B_j)$. By the triangle inequality,
\[
    \delta(D)\le d(B_r,D)
    \le d(B_r,B_j)+\ell(B_j,D)
    =\delta(B_j)+\ell(B_j,D).
\]
Thus all envy-freeness constraints hold.

We now show that every agent who changes packages when passing from $\sigma$ to $\sigma'$ is indifferent between her old and new packages. It suffices to show that every edge of the chosen paths is tight.

Consider an arrow $B_x\steparrow{g}B_r$ of $C$. By~\eqref{eq:own-offer}, the direct edge from $B_x$ to $Q_{xg}$ has length at most one. Since $B_r$ is the closest retained root to $Q_{xg}$ and $B_x$ is itself retained,
\[
    d(B_r,Q_{xg})\le d(B_x,Q_{xg})\le 1.
\]
Hence $\delta(Q_{xg})=d(B_r,Q_{xg})$. Since $\delta(B_r)=0$, both sides of~\eqref{eq:extra} sum to $d(B_r,Q_{xg})$ along the chosen shortest path. Thus every edge of this path is tight.

Consequently, every agent receives a favorite package under $\sigma'$. Hence $\sigma'$ is envy-free for $\mathcal{B}'$ and $p'$, proving (I1).

\paragraph{Subsidy bound (I2).}
By~\eqref{eq:weight}, $w'_j\ge w_j\ge1$ for every $j$. The starting subsidies of old bundles and offers are nonnegative, and so are the increases in~\eqref{eq:increase}. Hence $p'_j\ge0$ for every $j$. It remains to show that $p'_j<2+\log_2 w'_j$. We distinguish three cases.
\begin{itemize}[leftmargin=1.6em,itemsep=3pt,topsep=4pt]
\item If $B_j\notin X$, then $p_j<1$ and $B'_j=B_j$. The increase is at most one dollar, so $p'_j<2\le 2+\log_2 w'_j$.
\item If $B_j\in Y$, then $\delta(B_j)=0$. If we enlarge $B_j$, we subtract one dollar to form the offer and give back at most one. In either case $p'_j\le p_j<2+\log_2 w_j=2+\log_2 w'_j$.
\item If $B_j\in E$, then $B_j$ lies outside the cycle by condition~\ref{it:compatible}. Its subsidy increases by at most one dollar and its weight doubles. Hence
\[
      p'_j\le p_j+1<2+\log_2 w_j+1=2+\log_2 w'_j.
\]
\end{itemize}
This proves (I2) for $p'$ and $w'$.

\paragraph{Weight bound.}
By~\eqref{eq:weight}, $W'=W+w(E)$. If $k\ge n$, then $E=\varnothing$ and hence $W'=W$. If $k<n$, then
\[
    \frac{W'}{W}=1+\frac{w(E)}{W}\le 1+\frac{4b}{k}.
\]
This proves the weight bound in~\eqref{eq:progress}.
\end{proof}

\begin{proof}[Proof of Lemma~\ref{lem:round}]
Form the offers and compute the distances defined in Section~\ref{sec:offers}. If $k\ge |X|$, use the construction in Section~\ref{sec:many}. Otherwise, rank the roots for each offer and apply Lemma~\ref{lem:selection}. In either case we obtain a valid proposal cycle of length $b\ge 1$. By Lemma~\ref{lem:exchange}, the update allocates $b$ goods, preserves both invariants, and satisfies the weight bound in~\eqref{eq:progress}.

\paragraph{Computing a round.}
Querying each agent about the $n$ old bundles and the $k|X|$ offers takes at most $n(n+k|X|)\le n^2(1+k)$ value queries.

We run Dijkstra's algorithm from each root. Since offers have no outgoing edges, we only need to process the $n$ old bundles, updating the distances to all bundles and offers at each step. Each step takes $O(kn)$ time, so computing all distances takes $O(kn^3)$ time. We store predecessors to recover the chosen shortest paths.

Sorting at most $n$ roots for each of the $k|X|$ offers also fits within this time bound. Finding a proposal cycle takes $O(|X|)$ time when $k\ge |X|$ and $O(k|X|^3)$ time otherwise by Lemma~\ref{lem:selection}. Once the cycle is found, identifying the skipped roots and updating the weights, subsidies, bundles and matching takes $O(n^2)$ time.

Thus, one round uses $O(kn^3)$ arithmetic operations and comparisons. All choices are deterministic.
\end{proof}

\section{Finding a Valid Proposal Cycle}\label{sec:selection}

We now prove Lemma~\ref{lem:selection}. Suppose $1\le k<|X|$. Recall that each pair $(B_x,g)$ of a root and an unallocated good induces a ranking of $X$. We seek a proposal cycle $C$ of length $b$ such that no arrow skips a root of $C$ and the total weight of the skipped roots is at most $4bW/k$.

\subsection{From shortlists to a valid cycle}

\paragraph{Limiting the skipped weight.}
Write $W_X=w(X)=\sum_{B_r\in X}w_r$. We allow an arrow $a$ as a candidate if
\[
    w(\operatorname{pre}(a))<\frac{4W_X}{k}.
\]
For each pair $(B_x,g)$, let $L(B_x,g)$ be the \emph{shortlist} of roots $B_r$ for which $B_x\steparrow{g}B_r$ is a candidate arrow.

For any proposal cycle $C$ of length $b$ consisting of candidate arrows, we have
\begin{equation}\label{eq:skip}
    w(E)\le\sum_{a\in C}w(\operatorname{pre}(a))
    < b\cdot\frac{4W_X}{k}
    \le\frac{4b}{k}W.
\end{equation}
This establishes condition~\ref{it:cost}.

For $k\ge4$, each shortlist is precisely the shortest prefix of its ranking with total weight at least $4W_X/k$. For $k\le4$, every shortlist contains all the roots.

\paragraph{Getting distinct goods.}
Fix an order $g_1,\dots,g_k$ of the unallocated goods. We restrict our search to nonempty closed walks of candidate arrows whose goods form a subsequence of $g_1,\dots,g_k$. This ensures that the goods are distinct and allows us to use dynamic programming. The following lemma guarantees the existence of such a walk when the shortlists have sufficiently large weight.

\begin{lemma}[Return]\label{lem:return}
Suppose $w(L(B_x,g_i))\ge 4W_X/k$ for every root $B_x\in X$ and every $i=1,\dots,k$. From any fixed root $R_0\in X$ there is a walk $R_0,R_1,\dots,R_k$ with $R_i\in L(R_{i-1},g_i)$ for all $i$ that visits some root twice.
\end{lemma}

We prove Lemma~\ref{lem:return} in Section~\ref{sec:return}.

\begin{proof}[Proof of Lemma~\ref{lem:selection}]
If $k\le4$, every shortlist contains all the roots, so we can take a loop. Otherwise, Lemma~\ref{lem:return} guarantees a walk following the goods $g_1,\dots,g_k$ in order that visits some root twice. The portion between these two visits is a nonempty closed walk.

Among all nonempty closed walks of candidate arrows whose goods form a subsequence of $g_1,\dots,g_k$, choose one of minimum length, denoted by $C$. We claim that $C$ is a valid proposal cycle.

First, $C$ is a cycle, since any intermediate repetition of a root would give a shorter nonempty closed walk. Its goods are distinct by construction, and condition~\ref{it:cost} follows from~\eqref{eq:skip}.

To establish condition~\ref{it:compatible}, suppose an arrow $B_x\steparrow{g}B_r$ of $C$ skips a root $B_z$ of $C$. Since $B_z$ precedes $B_r$ in the ranking for $(B_x,g)$, it also belongs to $L(B_x,g)$. We can therefore take the shortcut
\[
    B_x\steparrow{g}B_r\longrightarrow\cdots\longrightarrow B_z
      \qquad\longmapsto\qquad B_x\steparrow{g}B_z .
\]
If $B_z=B_x$, the shortcut gives a loop. In either case, the shortcut removes at least one arrow and preserves the cyclic order of the remaining goods. Starting with the good of smallest remaining index therefore gives a shorter nonempty closed walk whose goods form a subsequence of $g_1,\dots,g_k$, a contradiction.

\paragraph{Finding a shortest closed walk.}
Fix a starting root $B_s$. We seek a shortest nonempty walk from $B_s$ back to $B_s$ whose goods form a subsequence of $g_1,\ldots,g_k$. We use dynamic programming, processing the goods in order.

For each $i=0,\ldots,k$ and each root $B_y$, let $D_i(B_y)$ denote the minimum length of a nonempty walk of candidate arrows from $B_s$ to $B_y$ using a subsequence of $g_1,\ldots,g_i$. If no such walk exists, set $D_i(B_y)=\infty$. In particular, $D_0(B_y)=\infty$ for every root, including $B_s$, since we exclude the empty walk.

Suppose we have computed $D_{i-1}$. Any walk using a subsequence of $g_1,\ldots,g_i$ either omits $g_i$ or uses it as its last step. We can therefore compute $D_i(B_y)$ by taking the minimum over the following possibilities.
\begin{itemize}[leftmargin=1.6em,itemsep=3pt,topsep=4pt]
\item \textbf{Skip $g_i$.} We retain the value $D_{i-1}(B_y)$.
\item \textbf{Start a walk with $g_i$.} If $B_s\steparrow{g_i}B_y$ is a candidate arrow, we obtain a walk of length one.
\item \textbf{Extend an existing walk with $g_i$.} For every candidate arrow $B_x\steparrow{g_i}B_y$, we can extend a walk reaching $B_x$ using earlier goods, obtaining a walk of length $D_{i-1}(B_x)+1$ whenever $D_{i-1}(B_x)<\infty$.
\end{itemize}

After processing all $k$ goods, $D_k(B_s)$ is the length of a shortest nonempty closed walk starting at $B_s$ and respecting the order of the goods. We repeat the computation for every starting root and take the smallest value obtained. Storing predecessors allows us to recover the corresponding cycle.

\paragraph{Running time.}
Constructing all shortlists takes $O(k|X|^2)$ time. For each of the $|X|$ starting roots, we process at most $|X|^2$ candidate arrows for each of the $k$ goods. The total running time is therefore $O(k|X|^3)$. All ties are broken deterministically.
\end{proof}

\subsection{A walk that revisits a root}\label{sec:return}
We now prove Lemma~\ref{lem:return} via the probabilistic method.

\begin{proof}[Proof of Lemma~\ref{lem:return}]
Fix any starting root $R_0\in X$. Draw $R_1,\dots,R_k$ independently from the whole set $X$. Each draw chooses root $B_x$ with probability $\mu(B_x)=w_x/W_X$.
Call the sequence \emph{valid} if every draw happens to land on the required shortlist, that is, if $R_i\in L(R_{i-1},g_i)$ for every $i$.

Whatever the previous draws, the next shortlist contains at least a $4/k$ fraction of the total weight. The next draw therefore lands on it with probability at least $4/k$. Multiplying these lower bounds gives
\begin{equation}\label{eq:valid-lb}
    \Pr(\text{valid})\ge \left(\frac{4}{k}\right)^k.
\end{equation}

\paragraph{Valid walks without repetitions.}
We will prove by induction on $k$ that for \emph{any} system of nonempty shortlists, if every valid walk from $R_0$ visits distinct roots, then
\begin{equation}\label{eq:valid-ub}
    \Pr(\text{valid})<\left(\frac{4}{k}\right)^k.
\end{equation}
The weight assumption on the shortlists is only needed for the lower bound~\eqref{eq:valid-lb}. We prove the upper bound~\eqref{eq:valid-ub} for arbitrary nonempty shortlists so that we can apply induction to a shorter walk whose shortlists may no longer satisfy the weight assumption.

For $k=1$ the claim follows from $\Pr(\text{valid})\le 1<4$.
Suppose $k\ge 2$ and no valid walk from $R_0$ repeats a root.
We reveal the draws in two stages. First reveal the even positions. Then try to fill the gaps at the odd positions (Figure~\ref{fig:parity}).
After $R_0$ there are $s=\lfloor k/2\rfloor$ even positions and $t=\lceil k/2\rceil$ odd ones.

\begin{figure}[htbp]
\centering
\begin{tikzpicture}[
  >=Stealth,
  ev/.style={draw=black!75, circle, minimum size=19pt, inner sep=1pt, font=\small},
  od/.style={draw=setdraw, dashed, fill=setfill, rounded corners=3pt, minimum width=21pt, minimum height=19pt, inner sep=2pt, font=\small},
  st/.style={->, thick, draw=black!75}
]
  \node[ev] (x0) at (0, 0)    {$R_0$};
  \node[od] (S1) at (1.45, 0) {$S_1$};
  \node[ev] (x2) at (2.9, 0)  {$R_2$};
  \node[od] (S3) at (4.35, 0) {$S_3$};
  \node[ev] (x4) at (5.8, 0)  {$R_4$};
  \node[od] (S5) at (7.25, 0) {$S_5$};
  \node[ev] (x6) at (8.7, 0)  {$R_6$};
  \node[od] (S7) at (10.15,0) {$S_7$};

  \draw[st] (x0) -- node[above, font=\small] {$1$} (S1);
  \draw[st] (S1) -- node[above, font=\small] {$2$} (x2);
  \draw[st] (x2) -- node[above, font=\small] {$3$} (S3);
  \draw[st] (S3) -- node[above, font=\small] {$4$} (x4);
  \draw[st] (x4) -- node[above, font=\small] {$5$} (S5);
  \draw[st] (S5) -- node[above, font=\small] {$6$} (x6);
  \draw[st] (x6) -- node[above, font=\small] {$7$} (S7);
\end{tikzpicture}
\caption{Once the even positions are fixed, each odd position has its own set of possible roots. Picking one root from each box gives a valid walk.}
\label{fig:parity}
\end{figure}
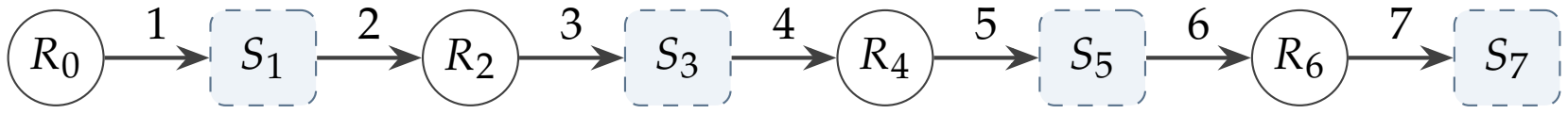

\paragraph{The even positions.}
We view $R_0,R_2,\ldots,R_{2s}$ as a walk of length $s$, grouping consecutive steps of the original walk in pairs.

For each $j=1,\ldots,s$ and each root $B_u$, define a new shortlist $L'_j(B_u)$ consisting of all roots $B_v$ that can be reached from $B_u$ in two steps using $g_{2j-1}$ and $g_{2j}$. In other words, $B_v\in L'_j(B_u)$ if there exists an intermediate root $B_z$ such that both steps
\[
    B_u\steparrow{g_{2j-1}}B_z\steparrow{g_{2j}}B_v
\]
are allowed by the original shortlists. Since every original shortlist is nonempty, every new shortlist is also nonempty.

The sequence $R_0,R_2,\ldots,R_{2s}$ can be completed to a valid walk if and only if
\[
    R_{2j}\in L'_j(R_{2j-2})
    \qquad\text{for every }j=1,\ldots,s.
\]
Indeed, whenever these conditions hold, we can choose an intermediate root $R_{2j-1}$ for each pair of consecutive even positions. If $k$ is odd, we can also choose any root from the final shortlist for $R_k$.

Thus, completing the even positions is possible precisely when they form a valid walk of length $s$ with respect to the new shortlists. Moreover, every such walk must visit distinct roots, since otherwise its completion would be a valid walk of length $k$ with a repeated root.

Since $R_2,R_4,\ldots,R_{2s}$ are independent samples from $\mu$, we can apply the induction hypothesis to the new shortlists, obtaining
\[
    \Pr(\text{the even positions can be completed})
    <\left(\frac{4}{s}\right)^s.
\]

\paragraph{The odd positions.}
We now bound the probability that the odd draws complete the walk. Fix a sequence of even positions $R_0,R_2,\ldots,R_{2s}$ that admits a valid completion.

For each odd $i<k$, let $S_i$ be the set of roots $B_z$ for which both steps
\[
    R_{i-1}\steparrow{g_i}B_z\steparrow{g_{i+1}}R_{i+1}
\]
are allowed by the original shortlists. If $k$ is odd, the final position has no successor, so we set $S_k=L(R_{k-1},g_k)$. All these sets are nonempty since the even positions admit a valid completion.

Observe that the choice of a root at one odd position does not constrain the choices at any other odd position. Indeed, each odd position is adjacent only to even positions, which we have already fixed. Thus, \emph{any} choice of one root from each $S_i$ gives a valid walk.

We claim that the sets $S_i$ are pairwise disjoint. Suppose that some root belongs to both $S_i$ and $S_j$ for distinct odd positions $i$ and $j$. We could then choose this root at both positions and fill each remaining odd position with any root from its corresponding set. This would give a valid walk visiting the same root twice, contradicting our assumption.

Conditioning on the even draws leaves the odd draws independent with distribution $\mu$. Since the sets $S_i$ are pairwise disjoint, $\sum_{i\text{ odd}}\mu(S_i)\le1$. The arithmetic--geometric mean inequality therefore gives
\[
    \Pr(\text{valid}\mid R_2,R_4,\ldots,R_{2s})
    =\prod_{i\text{ odd}}\mu(S_i)
    \le\left(\frac{\sum_{i\text{ odd}}\mu(S_i)}{t}\right)^t
    \le\left(\frac{1}{t}\right)^t.
\]

If the even positions cannot be completed, the conditional probability is zero. Otherwise it is at most $(1/t)^t$. Multiplying this bound by the probability that the even positions can be completed gives
\[
  \Pr(\text{valid})
   <\left(\frac{4}{s}\right)^s\left(\frac{1}{t}\right)^t
   \le 2^k\left(\frac{2}{k}\right)^k
   =\left(\frac{4}{k}\right)^k.
\]
Here $4^s\le 2^k$, and we applied the same mean inequality to $s$ copies of $1/s$ and $t$ copies of $1/t$.
This proves~\eqref{eq:valid-ub}. It contradicts~\eqref{eq:valid-lb} for our shortlists, so some valid walk visits a root twice.
\end{proof}

\section{Conclusion}
We have shown that a subsidy of \(O(\log n)\) per agent suffices for arbitrary monotone valuations with marginal values bounded by one. The gap between this bound and the one-dollar lower bound remains open. In particular, does the one-dollar guarantee for additive and dichotomous valuations extend to all monotone valuations?

A second open problem is to improve the subsidy bound for valuations that need not be monotone. For nonnegative valuations with marginal values in \([-1,1]\), the best known upper bound is \(O(\sqrt{n\log n})\) per agent, due to Dupré la Tour and Suzuki~\cite{DS26}. When \(n\) is a prime power, Dupré la Tour and Fujii~\cite{DF25} obtained the same bound without the nonnegativity assumption. Since our approach relies heavily on monotonicity, improving these bounds may require new techniques.

\bigskip

\noindent\textbf{Declaration of generative AI use. } The authors initially established, without AI assistance, that a subsidy of two dollars per agent suffices to achieve envy-freeness if at most \(n-1\) goods may remain unallocated. Their proof relied on an application of the KKM lemma, arranging the goods along a line and treating the resulting interval as a divisible cake. However, the authors were unable to determine how to allocate the remaining goods without substantially increasing the subsidies.

The authors subsequently asked ChatGPT 6.2 whether such a completion was possible. ChatGPT 6.2 proposed a technically involved proof establishing the existence of a complete envy-free allocation with a polylogarithmic subsidy per agent. Through a series of further interactions with ChatGPT 6.2 and ChatGPT 6.3, the argument was progressively refined, ultimately yielding an \(O(\log n)\) per-agent subsidy bound and a deterministic polynomial-time algorithm.  The authors contributed to writing and refining the exposition, with particular emphasis on clarifying the intuition behind the argument and making the proof accessible to readers.

The authors take full responsibility for the contents of this paper, including the correctness of all results and proofs.


\begin{thebibliography}{99}

\bibitem{ADG91}
Ahmet Alkan, Gabrielle Demange, and David Gale.
\href{https://doi.org/10.2307/2938172}{Fair allocation of indivisible goods and criteria of justice}.
\emph{Econometrica}, 59(4), pp.~1023--1039, 1991.

\bibitem{ALMS26}
Haris Aziz, Xinhang Lu, Simon Mackenzie, and Mashbat Suzuki.
\href{https://arxiv.org/abs/2511.04891}{Fair division with indivisible goods, chores, and cake}.
In \emph{Proceedings of the 27th ACM Conference on Economics and Computation (EC)}, 2026.

\bibitem{BKNS22}
Siddharth Barman, Anand Krishna, Yadati Narahari, and Soumyarup Sadhukhan.
\href{https://doi.org/10.24963/ijcai.2022/9}{Achieving envy-freeness with limited subsidies under dichotomous valuations}.
In \emph{Proceedings of the 31st International Joint Conference on Artificial Intelligence (IJCAI)}, pp.~60--66, 2022.

\bibitem{BDNSV20}
Johannes Brustle, Jack Dippel, Vishnu V. Narayan, Mashbat Suzuki, and Adrian Vetta.
\href{https://doi.org/10.1145/3391403.3399447}{One dollar each eliminates envy}.
In \emph{Proceedings of the 21st ACM Conference on Economics and Computation (EC)}, pp.~23--39, 2020.

\bibitem{CI21}
Ioannis Caragiannis and Stavros D. Ioannidis.
\href{https://doi.org/10.1007/978-3-030-94676-0_29}{Computing envy-freeable allocations with limited subsidies}.
In \emph{Proceedings of the 17th International Conference on Web and Internet Economics (WINE 2021)}, pp.~522--539, 2022.

\bibitem{CKMS21}
Bhaskar Ray Chaudhury, Telikepalli Kavitha, Kurt Mehlhorn, and Alkmini Sgouritsa.
\href{https://doi.org/10.1137/20M1359134}{A little charity guarantees almost envy-freeness}.
\emph{SIAM Journal on Computing}, 50(4), pp.~1336--1358, 2021.

\bibitem{DF25}
Max Dupr\'e la Tour and Kaito Fujii.
\href{https://arxiv.org/abs/2509.16802}{Discrepancy and fair division for non-additive valuations}.
arXiv:2509.16802, 2025.

\bibitem{DS26}
Max Dupr\'e la Tour and Mashbat Suzuki.
\href{https://arxiv.org/abs/2609.08272}{Subquadratic subsidies for nonnegative or nonpositive valuations}.
arXiv:2609.08272, 2026.

\bibitem{Foley67}
Duncan K. Foley.
\href{https://cir.nii.ac.jp/crid/1571698599694155392}{Resource allocation and the public sector}.
\emph{Yale Economic Essays}, 7(1), pp.~45--98, 1967.

\bibitem{GSW26}
Jugal Garg, Eklavya Sharma, and Xiaowei Wu.
\href{https://arxiv.org/abs/2609.15208}{Tight subsidy bounds for weighted proportional allocation of mixed manna}.
arXiv:2609.15208, 2026.

\bibitem{GIKMSTYY24}
Hiromichi Goko, Ayumi Igarashi, Yasushi Kawase, Kazuhisa Makino, Hanna Sumita, Akihisa Tamura, Yu Yokoi, and Makoto Yokoo.
\href{https://doi.org/10.1016/j.geb.2023.12.006}{A fair and truthful mechanism with limited subsidy}.
\emph{Games and Economic Behavior}, 144, pp.~49--70, 2024.

\bibitem{HS19}
Daniel Halpern and Nisarg Shah.
\href{https://doi.org/10.1007/978-3-030-30473-7_25}{Fair division with subsidy}.
In \emph{Proceedings of the 12th International Symposium on Algorithmic Game Theory (SAGT)}, pp.~374--389, 2019.

\bibitem{JPZ21}
Du\v{s}ko Joji\'c, Gaiane Panina, and Rade \v{Z}ivaljevi\'c.
\href{https://doi.org/10.1137/20M1331949}{Splitting necklaces, with constraints}.
\emph{SIAM Journal on Discrete Mathematics}, 35(2), pp.~1268--1286, 2021.

\bibitem{KMSTY25}
Yasushi Kawase, Kazuhisa Makino, Hanna Sumita, Akihisa Tamura, and Makoto Yokoo.
\href{https://doi.org/10.1016/j.artint.2025.104406}{Towards optimal subsidy bounds for envy-freeable allocations}.
\emph{Artificial Intelligence}, 348, Article~104406, 2025.

\bibitem{KEetal25}
Noga Klein Elmalem, Haris Aziz, Rica Gonen, Xin Huang, Kei Kimura, Indrajit Saha, Erel Segal-Halevi, Zhaohong Sun, Mashbat Suzuki, and Makoto Yokoo.
\href{https://arxiv.org/abs/2502.09006}{Whoever said money won't solve all your problems? Weighted envy-free allocation with subsidy}.
arXiv:2502.09006, 2025.

\bibitem{KKM29}
Bronis\l aw Knaster, Casimir Kuratowski, and Stefan Mazurkiewicz.
\href{https://doi.org/10.4064/fm-14-1-132-137}{Ein Beweis des Fixpunktsatzes f\"ur $n$-dimensionale Simplexe}.
\emph{Fundamenta Mathematicae}, 14, pp.~132--137, 1929.

\bibitem{KMNP26}
Pooja Kulkarni, Ruta Mehta, Vishnu V. Narayan, and Tomasz Ponitka.
\href{https://doi.org/10.65109/DXUE6939}{Online fair division with subsidy: When do envy-free allocations exist, and at what cost?}
In \emph{Proceedings of the 25th International Conference on Autonomous Agents and Multiagent Systems (AAMAS)}, pp.~348--356, 2026.

\bibitem{LSSX26}
Bo Li, Ankang Sun, Mashbat Suzuki, and Shiji Xing.
\href{https://wine2026conf.github.io/}{Optimal subsidy for envy-free allocations with monotone valuations in multigraphs}.
\emph{22nd Conference on Web and Internet Economics (WINE)}, 2026.
Earlier version available as \href{https://arxiv.org/abs/2502.13671}{arXiv:2502.13671}.

\bibitem{LLSW24}
Shengxin Liu, Xinhang Lu, Mashbat Suzuki, and Toby Walsh.
\href{https://doi.org/10.1613/jair.1.15800}{Mixed fair division: A survey}.
\emph{Journal of Artificial Intelligence Research}, 80, pp.~1373--1406, 2024.

\bibitem{LMS26}
Xinhang Lu, Simon Mackenzie, and Mashbat Suzuki.
\href{https://arxiv.org/abs/2607.10089}{Optimal subsidy bounds for goods and chores: One dollar each suffices}.
arXiv:2607.10089, 2026.

\bibitem{MM26}
Pasin Manurangsi and Raghu Meka.
\href{https://doi.org/10.46298/theoretics.26.18}{Tight lower bound for multicolor discrepancy}.
\emph{TheoretiCS}, 5, Article~18, pp.~1--13, 2026.

\bibitem{Maskin87}
Eric S. Maskin.
\href{https://doi.org/10.1007/978-1-349-07357-3_12}{On the fair allocation of indivisible goods}.
In George R. Feiwel, editor, \emph{Arrow and the Foundations of the Theory of Economic Policy}, pp.~341--349. Macmillan, 1987.

\bibitem{McD89}
Colin McDiarmid.
\href{https://doi.org/10.1017/CBO9781107359949.008}{On the method of bounded differences}.
In \emph{Surveys in Combinatorics, 1989}, London Mathematical Society Lecture Note Series, vol.~141, pp.~148--188. Cambridge University Press, 1989.

\bibitem{NSV21}
Vishnu V. Narayan, Mashbat Suzuki, and Adrian Vetta.
\href{https://doi.org/10.1007/978-3-030-85947-3_25}{Two birds with one stone: Fairness and welfare via transfers}.
In \emph{Proceedings of the 14th International Symposium on Algorithmic Game Theory (SAGT)}, pp.~376--390, 2021.

\bibitem{PV26}
Surya Panchapakesan and Rohit Vaish.
\href{https://arxiv.org/abs/2610.14994}{Best-of-both-worlds fair division via subsidies}.
arXiv:2610.14994, 2026.

\bibitem{SS26}
Mainak Sarkar and Soumyarup Sadhukhan.
\href{https://arxiv.org/abs/2609.14465v2}{Envy-free chore allocation with unit subsidies under negative dichotomous valuations}.
arXiv:2609.14465v2, 2026.

\bibitem{WW25}
Yuanyuan Wang and Tianze Wei.
\href{https://arxiv.org/abs/2505.23251}{Achieving equitability with subsidy}.
arXiv:2505.23251, 2025.

\bibitem{WXZ25a}
Xiaowei Wu, Quan Xue, and Shengwei Zhou.
\href{https://doi.org/10.24963/ijcai.2025/454}{A little subsidy ensures MMS allocation for three agents}.
In \emph{Proceedings of the 34th International Joint Conference on Artificial Intelligence (IJCAI)}, pp.~4073--4081, 2025.

\bibitem{WXZ25b}
Xiaowei Wu, Quan Xue, and Shengwei Zhou.
\href{https://doi.org/10.24963/ijcai.2025/455}{Revisiting proportional allocation with subsidy: Simplification and improvements}.
In \emph{Proceedings of the 34th International Joint Conference on Artificial Intelligence (IJCAI)}, pp.~4082--4090, 2025.

\bibitem{WZZ23}
Xiaowei Wu, Cong Zhang, and Shengwei Zhou.
\href{https://doi.org/10.1007/978-3-031-48974-7_33}{One quarter each (on average) ensures proportionality}.
In \emph{Proceedings of the 19th International Conference on Web and Internet Economics (WINE 2023)}, pp.~582--599, 2024.

\bibitem{WZZ26}
Xiaowei Wu, Cong Zhang, and Shengwei Zhou.
\href{https://doi.org/10.1287/opre.2025.2478}{Subsidised proportionality in fair allocation}.
\emph{Operations Research}, published online, 2026.

\bibitem{Wu26}
Zekai Wu.
\href{https://arxiv.org/abs/2610.10272}{Asymptotic subsidies for envy-free allocation}.
Accepted at \href{https://ijtcs-faw2026.github.io/IJTCS-FAW2026/accepted-papers.html}{IJTCS-FAW 2026}.
arXiv:2610.10272, 2026.

\end{thebibliography}
\end{document}